\documentclass[letterpaper,12pt]{article}
\usepackage{paper}

\usepackage{amsmath}
\usepackage{booktabs}
\usepackage{array}
\usepackage{multirow}
\usepackage{graphicx}   
\usepackage{makecell}   
\usepackage{url}
\usepackage{xcolor,soul}

\title{Estimating Human vs.\ AI Visual Data Consumption by Sector}

\author{Ivan V. Baji\'{c}}

\date{\small School of Engineering Science\\Simon Fraser University\\Burnaby, BC, Canada}

\begin{document}
\maketitle

%% -------------------------------------------------------------------
\begin{abstract}
Visual data is generated at unprecedented scale across various platforms: surveillance systems,
autonomous vehicles, satellites, industrial sensors, and consumer devices.
Yet the question of who --- or what --- actually views this data does not appear to have been 
systematically studied.
In this paper we make an attempt at answering this question, building our estimates sector-by-sector,  bottom-up, in order to quantify the global distribution of visual data consumption across three
categories: viewed exclusively by humans, ``seen'' exclusively by AI systems,
and consumed by both.
Across eight major sectors, our overall estimate places AI-only processing at
approximately 92\% of all visual data by volume, human-only viewing at less than
1\%, and dual human+AI consumption at roughly 7\%.
These findings have direct implications for visual signal processing and compression, technologies that have traditionally been developed with human-only use in mind. 
\end{abstract}

%% ------------------------------------------------------------
\section{Introduction}

Each day, cameras and and other imaging sensors produce visual data at a scale that far exceeds human capacity to view it.
A billion surveillance cameras run continuously.
Tens of millions of vehicles equipped with advanced driver-assistance systems
(ADAS) capture and analyze camera and LiDAR data in real time.
Satellites photograph most of the Earth's landmass daily.
Industrial machine vision systems inspect various products on assembly lines at
machine speed.
Against this backdrop of automated visual analysis, over 5 billion consumer photographs are taken daily, largely intended for sharing and human viewing. 

The question of what fraction of all visual data is ever seen by a human eye
is, surprisingly, unanswered in the literature.
Existing studies address related but narrower questions: how much data is
generated overall~\cite{Reinsel2018}, what volume flows through internet
infrastructure~\cite{Sandvine2024}, and how large the machine vision market is~\cite{GrandView2025}.
None explicitly studies visual data from the perspective of the intended user: human-only, AI-only, and both. This paper is the first step in this direction. Specifically, the paper presents:
\begin{enumerate}
  \item A formal taxonomy distinguishing human-only, AI-only, and dual
        (human + AI) visual data consumption, with explicit criteria for each
        category.
  \item A bottom-up estimation methodology for computing sector-level volumes
        and viewer-type splits from heterogeneous industry data sources.
  \item Sector-by-sector estimates for eight major visual data categories, with
        uncertainty ranges and documented sources.
  \item A discussion of the downstream implications of these estimates, especially for visual data compression.
\end{enumerate}

This paper provides initial estimates from fairly sparse publicly available data. The hope is that subsequent studies will refine these estimates and make them a part of regular industry reports like~\cite{CiscoVNI2022,Bitmovin_report_2026,Ericsson_report_2026}.

%% ------------------------------------------------------------
\section{Related Work}

\paragraph{Visual data volume.}
Several studies have characterized the total volume of data generated globally.
IDC's Data Age reports estimate that the global datasphere will reach 175
zettabytes by 2025, with video and imagery constituting the majority of new
data~\cite{Reinsel2018}.
Photutorial~\cite{Photutorial2026} and PetaPixel~\cite{PetaPixel2025} report approximately 5.5 trillion
photos taken annually.
These works establish aggregate volumes but do not partition by viewer type.

\paragraph{Machine vision markets.}
Market research firms including Grand View Research, MarketsandMarkets, and
IHS Markit have extensively studied the industrial machine vision market, valued
at approximately \$15 billion globally in 2025 and growing at ${\sim}7$\% compound annual growth rate~\cite{GrandView2025,MarketsandMarkets2025}.
These studies focus on economic output, not on data volume or the human/AI viewing split.

\paragraph{Internet traffic composition.}
Sandvine~\cite{Sandvine2024}, Cisco~\cite{CiscoVNI2022}, and Ericsson~\cite{Ericsson_report_2026} publish annual global internet traffic reports.
These studies track video as a share of internet traffic (currently estimated at over 80\%) but do
not include visual data that never traverses the public internet --- a category that
includes most surveillance and industrial machine vision data.

\paragraph{Surveillance and CCTV}
IHS Markit (now S\&P Global) and Omdia have published estimates~\cite{IHSMarkit2021} of global
surveillance camera deployments, reaching 1 billion cameras by 2022. Arcadian AI~\cite{ArcadianAI2024} and similar vendors cite industry estimates that 99\% of footage is never reviewed by a human.
However, no peer-reviewed study has formally quantified the volume of footage
processed by AI versus human reviewers.

\paragraph{Autonomous vehicle sensing.}
Published technical documentation from Tesla, Waymo, and academic AV research
programs indicates that modern AV stacks generate 1--4 TB of sensor data per
vehicle per day \cite{Waymo2023,Tesla2024}.
With tens of millions of ADAS-equipped vehicles globally, this represents a
major and largely unquantified visual data stream.

This paper is the first attempt to synthesize these disparate sources of information 
into a unified framework that estimates the three-way partition of global visual
data by viewer type, with explicit methodology and uncertainty quantification.

%% ------------------------------------------------
\section{Taxonomy and Definitions}

\subsection{What counts as visual data}

We define \emph{visual data} as any digitally captured or digitally generated
representation of scenes, objects, or spatial structure intended for
interpretation of content.
This includes:
\begin{itemize}
  \item Still images: photographs, medical scans, satellite imagery, industrial inspection frames.
  \item Video: surveillance footage, dashcam streams, broadcast and streaming content.
  \item Depth and point cloud data:  LiDAR, structured light, time-of-flight sensors, when used for scene understanding rather than pure metrology.
\end{itemize}

We explicitly exclude audio waveforms, pure telemetry (temperature, accelerometer data), and text documents. Infrared and thermal imagery are included when used for scene interpretation. Generated content is included only when consumed after generation, not during generative model training.

\subsection{The three consumption categories}

We consider three usage categories, as described below. The boundaries between these categories can be nuanced and alternative definitions are possible, but we believe the definitions provided below are reasonable.

\textbf{Human-only (H):} Visual data that is viewed by at least one human as
the primary or intended recipient of its content, and that is not systematically processed by any automated computer vision pipeline for semantic analysis.
For example, a photograph stored only on a personal device and never passed through a cloud photo service would qualify for this case, as would a legacy CCTV footage stored on tape and never reviewed.

\textbf{AI-only (A):} Visual data that is processed by at least one automated system for semantic analysis (object detection, classification, segmentation, scene understanding, anomaly detection, etc.), and that is not viewed by a human.
Most surveillance footage, autonomous vehicle sensor data, and industrial inspection output falls in this category. Low-level signal processing (compression, denoising) does not constitute semantic analysis for the purpose of this study, even if performed by modern AI tools.

\textbf{Both (B):} Visual data that is both processed by an AI system for semantic analysis and viewed by a human. Social media content moderated by AI before human viewing, smartphone photographs processed by computational photography pipelines and then shared
with recipients, and radiological images reviewed by both an AI pre-screening system and a radiologist all qualify for this category.

\subsection{Unit of measurement}

We report volume in petabytes (PB) per day. Where sources report counts of other units of visual data (e.g., frames, images, scans), we apply representative
file-size assumptions documented per sector.
All estimates are \emph{generated} volume, rather than \emph{stored} volume, because automated systems frequently overwrite storage.

\subsection{Scope}

Most source data comes from reports covering calendar years 2024-2025. We examine eight sectors (surveillance, ADAS, satellite/aerial, industrial, consumer photography, social/streaming, medical, scientific) that together account for the majority of the global visual data volume. Some of these sectors can be further split in meaningful ways, but given the sparsity of data, further granularity was not pursued. 

%% --------------------------------------------------
\section{Estimation Methodology}

\subsection{Approach: structured Fermi estimation}

In the absence of direct measurement, we use \emph{structured Fermi estimation}~\cite{Mahajan_2014}: a bottom-up approach in which aggregate quantities are derived from  component estimates whose uncertainty can be bounded independently. This approach has been used in related domains, including estimates of global
internet traffic~\cite{Sandvine2024}, data center energy consumption~\cite{Masanet2020}, and digital carbon footprints~\cite{Freitag2021}.

\begin{table}[bt]
    \centering
    \caption{Estimates per sector $s$}
    \begin{tabular}{cl}
       \toprule
       Quantity  &  Meaning\\
       \midrule
         $V_s$    &  Daily visual data volume in sector $s$ in PB/day \\
         $p_H(s)$ & Fraction of visual data in sector $s$ seen only by humans \\
         $p_A(s)$ & Fraction of visual data in sector $s$ seen only by AI \\
         $p_B(s)$ & Fraction of visual data in sector $s$ seen by both humans and AI\\
       \bottomrule
    \end{tabular}
    \label{tab:estimated_quantities}
\end{table}

For each sector $s$, we estimate several quantities listed in Table~\ref{tab:estimated_quantities}, with the constraint that $p_H(s) + p_A(s) + p_B(s) = 1$. Using these quantities, the overall data volume estimates for each category -- $V_H$, $V_A$, $V_B$ -- can be obtained as  
$$  V_H = \sum_s p_H(s)\,V_s, \quad
  V_A = \sum_s p_A(s)\,V_s, \quad
  V_B = \sum_s p_B(s)\,V_s.
$$
Finally, the global percentage share of each category is the ratio of the overall data volume in that category ($V_H$, $V_A$, or $V_B$) to the total volume 
$V_{\text{total}} = V_H + V_A + V_B$.

\subsection{Volume estimation procedure}

For each sector $s$, $V_s$ is derived from one or more of the following sources, in order of preference:
\begin{enumerate}
  \item Published direct measurements (e.g., number of cameras $\times$ seconds per day $\times$ bitrate in bits/second).
  \item Market reports with deployment counts and technical specifications.
  \item Representative figures from technical documentation, such as vehicle sensor data rates, satellite imaging specifications, etc.
  \item Cross-validated estimates where multiple independent sources agree within a factor of two.
\end{enumerate}
For surveillance and ADAS, where deployment counts are large and bitrates are
known, the volume calculation is straightforward.
For sectors with sparse data (e.g., scientific imaging), we opt for conservative estimates, which are likely to be lower bounds on the actual data volume.

\subsection{Viewer-type split estimation procedure}

Assigning $p_H$, $p_A$, $p_B$ is the harder step and the primary source of
uncertainty.
We use three methods:
\begin{enumerate}
  \item \textit{Operational design inference:} For sectors where the system
        architecture makes human viewing structurally impossible at scale (e.g., ADAS
        real-time processing, industrial inspection at line speed), we assign
        $p_A(s) = 1$.
  \item \textit{Industry disclosure:} For sectors where organizations publish
        review rates, sampling rates, or human-viewing fractions (e.g., the
        often-cited ``99\% of CCTV footage is never watched''~\cite{ArcadianAI2024}), we
        use these with appropriate discounting for self-interest and precision.
  \item \textit{Platform policy analysis:} For consumer-facing platforms (social
        media, streaming), which are mainly intended for human viewing, platform AI-moderation policies and content review
        statistics give estimates of $p_B(s)$.
\end{enumerate}

\subsection{Uncertainty quantification and limitations}

For each sector, we report a point estimate and a plausible range spanning the
10\textsuperscript{th}--90\textsuperscript{th} percentile of our subjective uncertainty distribution.
Volume uncertainty is assumed to be within a factor of 2--5 for well-documented
sectors (surveillance, ADAS) and a factor of 5--10 for sectors with sparse data 
(e.g., scientific imaging).
Viewer-type split uncertainty is taken to be $\pm 20$\% 
for the primary category.

Because surveillance and ADAS together dominate the total volume, accounting for over $95$\% of visual data in our analysis, the global category shares are relatively insensitive to
uncertainty in the smaller sectors.
We analyze the sensitivity of estimates in Section~\ref{sec:aggregate}.

Our estimates do not account for visual data generated by systems not yet
publicly disclosed, developments that occurred after our data sources
were compiled, and regional heterogeneity
within sectors. We have also taken a conservative view of what ``AI viewing'' means: we consider only AI semantic analysis as ``AI viewing'' even though there are likely some lower-level AI processing steps involved even in visual data intended only for human viewing.

%% -----------------------------------------------
\section{Sector-by-Sector Analysis}
\label{sec:sector-estimates}

\subsection{Surveillance / CCTV}
\label{sec:surveillance}
\textbf{Volume.}
IHS Markit / Omdia estimate almost 1 billion surveillance cameras were
deployed globally as of 2022--2025~\cite{IHSMarkit2021}.
We use 900 million cameras as a conservative estimate. We assume a representative IP camera recording 1080p video at 30 frames per second, using H.265 compression, generates
approximately 1 GB/hour.
Assuming an average of 10 recording hours per day (many cameras record
continuously; some only when motion is detected), we get:
$900\text{M} \times 10\,\text{hr} \times 1\,\text{GB/hr} = 9{,}000\,\text{PB/day}$ 
(range: 4,000--15,000 PB/day).

\textbf{Viewer split.}
The industry estimate that 99\% of surveillance footage is never reviewed by a
human is widely cited \cite{ArcadianAI2024}, and it seems plausible
given the number of surveillance cameras in the billion range.
Of the processed footage processed, an increasing fraction is handled exclusively
by AI analytics, such as motion detection, anomaly flagging, and face recognition. Our estimates in this sector are: $p_H(s)= 0.01$, $p_A(s)= 0.70$, and $p_B(s)= 0.29$.
The ``Both'' category captures footage that triggers an AI alert, which is then
reviewed by a human operator.

\subsection{ADAS / Autonomous Vehicle Sensor Data}

\textbf{Volume.}
The number of vehicles with Level 1--2 ADAS is estimated to be over 80 million worldwide by 2026, according to~\cite{MobilityGlobal2025}. 
Published technical reports indicate modern autonomous vehicle (AV) sensor systems generate 1--4 TB per
vehicle per day from combined camera, LiDAR, and radar streams~\cite{Waymo2023,Tesla2024}.
Since ADAS systems often do not contain the full AV sensor stack, we take a  conservative estimate of 600 GB/vehicle/day average:
$80\text{M} \times 600\,\text{GB/day} = 48{,}000\,\text{PB/day}$
(range: 10,000--200,000 PB/day).

\textbf{Viewer split.}
ADAS systems process sensor data automatically without humans in the loop.
Drivers occasionally see the notifications from the system (e.g., lane departure warning), but not the sensor data itself. In this sector we estimate: $p_H(s)= 0$, $p_A(s)= 0.97$, and $p_B(s)= 0.03$.

\subsection{Satellite and Aerial Imagery}

\textbf{Volume.}
Planet Labs images the Earth's entire landmass (149 million km$^2$) daily at
3--5 meter resolution. Its 200+ satellite fleet generates approximately 1 PB/day~\cite{PlanetLabs2024}.
Maxar, Airbus Defence, ESA Sentinel~\cite{ESA2024}, NOAA, and national military
programs collectively generate comparable or larger volumes.
We estimate the global total at 200 PB/day (range: 100--500 PB/day).

\textbf{Viewer split.}
Commercial satellite analytics platforms (Orbital Insight, Palantir
Geostationary, AWS Ground Station) process the majority of imagery
automatically.
Government defense programs rely heavily on AI for initial screening before
human analyst review. In this sector we estimate: $p_H(s)= 0.03$, $p_A(s) = 0.80$, and $p_B(s)= 0.17$.

\subsection{Industrial Machine Vision}

\textbf{Volume.}
The global machine vision market was valued at approximately \$15 billion in
2025 \cite{GrandView2025,MarketsandMarkets2025}. 
Systems inspect billions of items per day across semiconductor fabrication,
pharmaceutical packaging, food sorting, and automotive manufacturing. Seagate estimates its factories generated an average of 80 TB/day worth of data in 2023--2025, majority of this accounting for machine vision, which involved inspecting 3 million images daily~\cite{DesignRush2025}. ABI Research estimates there are over 7.5 million factories worldwide in 2025~\cite{ABIResearch2025}. If each factory generated as much data as Seagate factories, industrial machine vision would produce 600 exabytes daily! However, most factories are not as automated, and there is large variation in terms of size and volume of production. For this sector we take a conservative estimate of 500 PB/day (range: 100--2,000 PB/day).

\textbf{Viewer split.}
Industrial inspection is specifically designed to remove humans from the visual data loop. The entire value proposition of industrial machine vision is that throughput exceeds human capacity for reliable inspection. 
Human review occurs only for sampled defects or system calibration. For this sector we estimate: $p_H(s) = 0.01$, $p_A(s) = 0.92$, and $p_B(s) = 0.07$.

\subsection{Consumer Photography}

\textbf{Volume.}
Approximately 5.5 trillion photos were taken globally in 2025
\cite{Photutorial2026,PetaPixel2025}, approximately 15 billion per day. Assuming JPEG or HEIC compression on smartphones for an average compressed file size of 3 MB, we get 45 PB/day
(range: 30--60 PB/day).

\textbf{Viewer split.}
We assume all consumer photographs are taken for human viewing. Most modern smartphones have a computational photography pipeline (e.g., HDR tone mapping), which may involve AI processing. However, we do not count such AI processing as ``AI viewing.'' We estimate that 20\% of photos are taken but never shared or uploaded, leaving them in
Human-only category. The remainder pass through cloud AI. In this sector we estimate: $p_H(s) = 0.20$, $p_A(s) =0$, and $p_B(s)= 0.80$.

\subsection{Social Media and Streaming Video}

\textbf{Volume.}
YouTube receives 500 hours of video per minute~\cite{YouTube2025}. Taking a conservative estimate of 1 GB/hour of video, as in Section~\ref{sec:surveillance}, this works out to approximately 43
PB/day.
Adding TikTok, Instagram Reels, Netflix, and other platforms, we estimate the total for social media and streaming video at 300 PB/day (range: 150--500 PB/day).

\textbf{Viewer split.}
All major platforms apply AI content moderation before or alongside human
viewing~\cite{Meta2024}.
Nearly all content is intended for  human viewers. In this sector we estimate: $p_H(s)= 0.15$, $p_A(s) = 0$, and $p_B(s) = 0.85$.

\subsection{Medical Imaging}

\textbf{Volume.}
The American College of Radiology estimates approximately 4 billion medical
images are produced annually in the United States alone~\cite{ACR2024}.
Applying a $4\times$ multiplier for global volume and a conservative 1 MB average file size, we arrive at
44 PB/year, or approximately 0.12 PB/day (range: 0.05--0.5 PB/day).

\textbf{Viewer split.}
AI pre-screening is now routine in many radiology workflows, with the FDA having
authorized over 1,000 AI/ML-enabled medical imaging devices as of 2025
\cite{Bhatt2025}.
However, a radiologist reviews most clinical images. Assuming about 5\% of images are detected by AI to be of insufficient quality and retaken, thereby never being seen by a medical professional, we estimate: $p_H(s)= 0.30$, $p_A(s)= 0.05$, $p_B(s)= 0.65$.

\subsection{Scientific Imaging}

\textbf{Volume.}
This sector encompasses astronomy, microscopy, oceanography, and climate
observation. The data is sparse, and data volumes vary greatly by facility. For example, the Vera Rubin Observatory generates 20 TB/night~\cite{LSST2009}), but microscopy labs likely generate much smaller amounts. For this sector we estimate 3 PB/day (range: 1--10 PB/day).

\textbf{Viewer split.}
Large survey instruments (telescopes, climate satellites) pipeline data through automated analysis before  human inspection. Smaller research labs may involve a lot of human viewing, but generate less data.
For this sector 2e estimate: $p_H(s)= 0.10$, $p_A(s)= 0.70$, and $p_B(s) = 0.20$.

%% -----------------------------------------------------
\section{Aggregate Estimates}
\label{sec:aggregate}

Table~\ref{tab:volume-estimates} summarizes the sector-level estimates and
viewer-type distribution.

\begin{table}[tb]
\centering
\caption{Sector-by-sector visual data volume and aggregate global viewer-type distribution based on the estimates in Section~\ref{sec:sector-estimates}.}
\label{tab:volume-estimates}
\resizebox{\textwidth}{!}{%
\begin{tabular}{lrrrrrrrr}
\toprule
\textbf{Sector} &
  \textbf{\makecell{$V_s$\\(PB/day)}} &
  \textbf{\makecell{Human\\(\%)}} &
  \textbf{\makecell{AI\\(\%)}} &
  \textbf{\makecell{Both\\(\%)}} &
  \textbf{\makecell{Human\\(PB/day)}} &
  \textbf{\makecell{AI\\(PB/day)}} &
  \textbf{\makecell{Both\\(PB/day)}} \\
\midrule
Surveillance / CCTV    & 9,000  & 1  & 70  & 29  & 90  & 6,300  & 2,610 \\
ADAS / AV sensors      & 48,000 & 0     & 97  & 3   & 0      & 46,560 & 1,440 \\
Satellite / aerial     & 200    & 3     & 80  & 17  & 6      & 160    & 34    \\
Industrial MV          & 500    & 1     & 92  & 7   & 5      & 460    & 35    \\
Consumer photography   & 45     & 20    & 0 & 80  & 9      & 0   & 36    \\
Social / streaming     & 300    & 15    & 0   & 85  & 45     & 0      & 255   \\
Medical imaging        & 0.12   & 30    & 5  & 65  & 0.036   & 0.006   & 0.078  \\
Scientific imaging     & 3      & 10    & 70  & 20  & 0.3    & 2.1    & 0.6   \\
\midrule
\textbf{Total (PB/day)}         & \textbf{${\sim}58{,}048$} & & & &
  \textbf{${\sim}155$} & \textbf{${\sim}53{,}482$} & \textbf{${\sim}4{,}411$} \\
\textbf{Global share (\%)}  & & & & &
  \textbf{${\sim}0.3\%$} & \textbf{${\sim}92.1\%$} & \textbf{${\sim}7.6\%$} \\
\bottomrule
\end{tabular}%
}
\end{table}

\textbf{Key finding:}
Based on our estimates, AI-only analysis accounts for approximately 92\% of all visual data by volume.
Approximately 7.6\% of all visual data is seen by both humans and AI, while human-only viewing accounts for only 0.3\% of visual data.
The result is dominated by ADAS/AV sensor data, which alone constitutes
approximately 83\% of total estimated visual data volume.

\textbf{Sensitivity analysis.}
Because ADAS/AV and surveillance together account for over 98\% of the estimated total volume, and AI analysis dominates in these sectors, global shares are fairly robust to uncertainty in other sectors. Even if data volume estimates in all other sectors are off by a factor of 10, the global
AI-only share remains above 85\%.
The findings are most sensitive to the following assumptions:
\begin{itemize}
  \item The per-vehicle data generation rate for ADAS was assumed to be 600 GB/day. It could plausibly range from 50 GB/day to 2,000 GB/day, depending on sensor configuration and fleet composition.
  \item The number of ADAS-equipped vehicles globally was assumed to be 80M, while a plausible range is  50M to 200M.
  \item The AI-only fraction of surveillance footage was assumed to be 70\%. If the majority of surveillance systems use older CCTV technology to simply store and rewrite after a while, without any AI analysis, then this estimate could plausibly fall down to 40\%.
\end{itemize}

Under pessimistic assumptions on all three parameters (50 GB/day, 50M vehicles, 40\%
surveillance AI-only), the ADAS + surveillance AI-only volume is still
approximately 7,000 PB/day, versus the remaining (H + B) volume of
${\sim}5{,}000$ PB/day.
Even in this pessimistic scenario, the majority of visual data is only seen by AI. Under optimistic assumptions (2,000 GB/day, 200M vehicles), the ADAS volume alone becomes 400,000 PB/day, resulting in AI-only fraction of around 97\%.

\textbf{Conclusion:} Based on the available data, \textbf{\textit{we can conclude with high confidence that the majority of visual data produced each day is seen only by AI}}. The balanced estimates presented in Table~\ref{tab:volume-estimates} place the AI-only share above 90\%, though the true value
likely lies somewhere between 60\% and 97\%, depending on ADAS sensor and fleet assumptions. Nonetheless, given the increasing trend of automation across sectors, the share of visual data seen only by AI is becoming larger. 

%% -----------------------------------------
\section{Implications for Visual Compression}

Compression is an important aspect of visual data management; however, it is not equally important across different sectors. For example, social media and video streaming rely on transmitting visual data from one device to another, across capacity-limited links, which makes compression crucial. On the other hand, ADAS sensor processing is largely performed onboard a vehicle, reducing the need for compression.\footnote{In ADAS processing, latency is crucial. Compressing sensory data would make it easier to move it around a vehicle, but it might introduce additional latency.} In this section, our goal is twofold. First, we want to estimate the fraction of visual data that requires compression. Second, for data that does require compression, we want to estimate what fraction is targeted at human viewing, AI-based analysis, or both. 

\textbf{Methodology.}
For each sector, we estimate the fraction of data that is utilized on-board (near the sensor) and the fraction utilized off-board (i.e., transmitted to another location for processing, analysis, or storage). We assume on-board data does not need to be compressed, while off-board data does. In some sectors, it is easy to estimate the fraction of on-board / off-board data. For example, in social media and video streaming, all data is utilized off-board, so all of it needs to be compressed. In other sectors, this is more speculative.

In addition, for data that require compression, we want to estimate the target user: human, AI, or both. Again, in some sectors, this is easy (e.g., with ADAS, all data is targeted at AI) and in other sectors it is more speculative. Even though the three categories parallel those in the earlier sections, here we give them slightly different labels due to the terminology that has emerged in the visual compression literature over the past decade. Human use is still abbreviated as H, but  when the target user of compressed visual data is AI, we refer to it as a `machine' (M). When the compressed data is intended for both human viewing and AI-based analysis, we refer to human-machine (H+M) use.

\begin{table}[tb]
\centering
\caption{Estimated compression requirements and targets by sector. For targets, we use the following abbreviations: `H' for human-only viewing, `M' for machine-only viewing, and `H+M' for human-machine dual use.}
\label{tab:compression-estimates}
\resizebox{\textwidth}{!}{%
\begin{tabular}{lrrrrc}
\toprule
\textbf{Sector} &
  \textbf{\makecell{Volume\\(PB/day)}} &
  \textbf{\makecell{On-device\\(\%)}} &
  \textbf{\makecell{Off-device\\(\%)}} &
  \textbf{\makecell{To compress\\(PB/day)}} &
  \textbf{\makecell{Compression\\target}} \\
\midrule
Surveillance / CCTV  & 9,000   & 10\% & 90\% & 8,100 & H+M \\
ADAS / AV sensors    & 48,000  & 95\% & 5\%  & 2,400 & M \\
Satellite / aerial   & 200     & 0\%  & 100\% & 200     & H+M \\
Industrial MV        & 500     & 70\% & 30\% & 150     & M \\
Consumer photography & 45      & 0\%  & 100\% & 45      & H \\
Social / streaming   & 300     & 0\%  & 100\% & 300     & H \\
Medical imaging      & 0.12    & 0\%  & 100\% & 0.12    & H+M \\
Scientific imaging   & 3       & 5\%  & 95\% & 2.9     & H+M \\
\midrule
\textbf{Total (PB/day)}       & \textbf{${\sim}58{,}048$} &
\textbf{${\sim}46{,}850$} & \textbf{${\sim}11{,}198$} &
  \textbf{${\sim}11{,}198$} & \\
\textbf{Global share (\%)}       &  
&
  \textbf{${\sim}80.7\%$} & \textbf{${\sim}19.3\%$} &
  \textbf{${\sim}19.3\%$} & \\
\bottomrule
\end{tabular}%
}
\end{table}

\textbf{Estimates.} Table~\ref{tab:compression-estimates} summarizes the estimated on-board / off-board fraction of data in each sector, along with the compression target for off-board data. Since ADAS data stays mostly on-board, the volume of data that requires compression is now dominated by surveillance video. We assumed that 90\% of surveillance video requires compression, but the actual figure might be as high as 100\%. Also, we assume that all surveillance video falls into the H+M use case, even though 99\% of it is never seen by humans~\cite{ArcadianAI2024}. This is because we don't know in advance which 1\% will actually be seen by humans, so the conservative approach is to set compression to target both human and machine use. 

\begin{figure}[tb]
    \centering
    \includegraphics[width=0.8\textwidth]{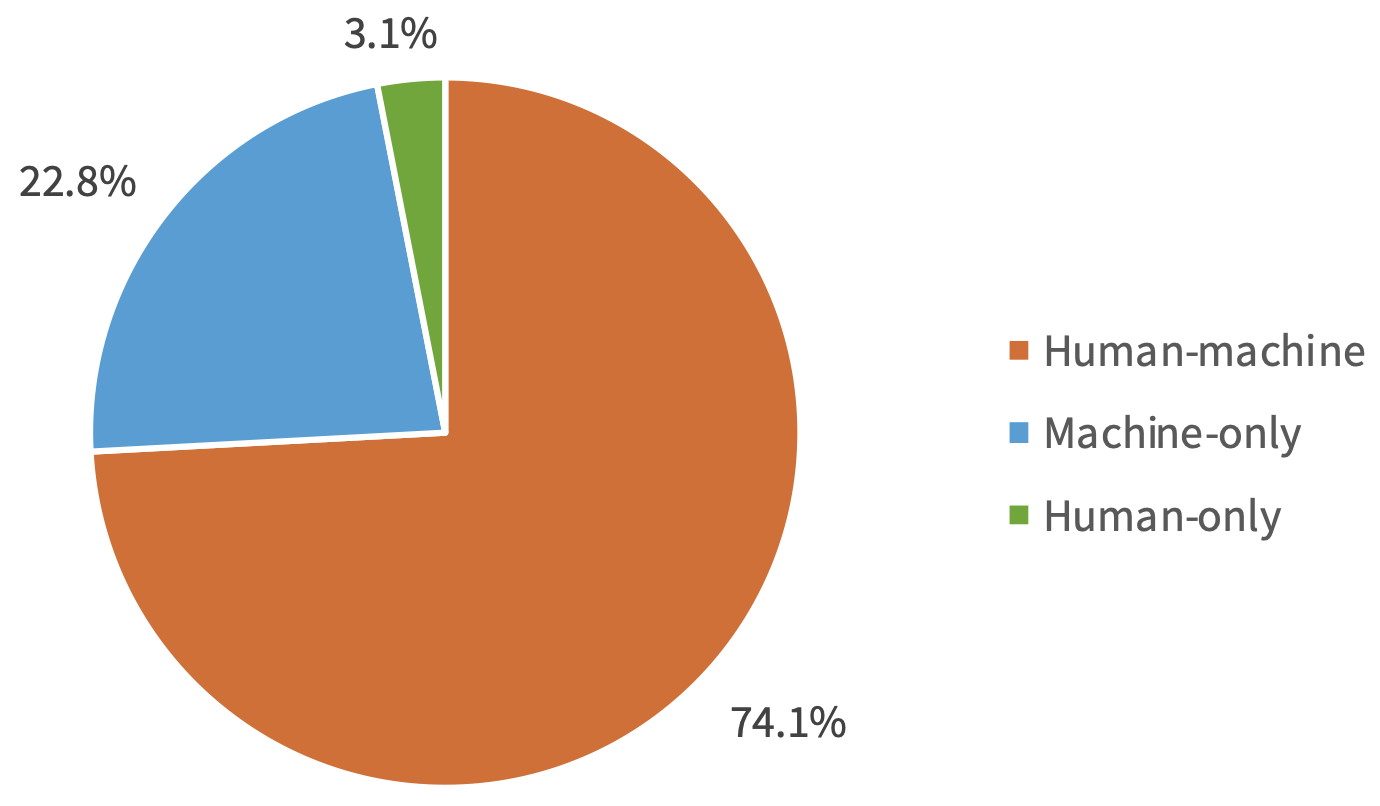}
    \caption{Distribution of visual data by compression target.}
    \label{fig:compression-target}
\end{figure}

Figure~\ref{fig:compression-target} shows the distribution of data across compression targets, derived from Table~\ref{tab:compression-estimates}. According to the figure, over 70\% of compressed visual data is intended for human-machine use, while only about 3\% is intended for human viewing alone. As the surveillance sector dominates this data volume, its target use case has the largest effect on the distribution in Figure~\ref{fig:compression-target}. A plausible scenario is that some portion of surveillance data is targeted at machine analysis only, while the rest is for human-machine use. This split would change the proportion of machine-only vs. human-machine use in Figure~\ref{fig:compression-target}, but it would not increase the human-only fraction. In other words, the vast majority (close to 97\%) of compressed visual data is intended for machine analysis, whether exclusively for that purpose, or in addition to human viewing. However, the existing visual compression infrastructure (including compression standards H.264, H.265, AV1, etc.) was developed for human viewing, the use case that currently accounts for only about 3\% of the data.

\textbf{Compression for machines.} Also known as \textit{coding for machines}, this area has received increasing attention over the past decade. The above analysis shows that this effort was well-justified, though it has not kept pace with developments across most of the sectors in our analysis. As already mentioned, the human-centered visual compression infrastructure in use today is grossly mismatched with the dominant use cases. It is encouraging that multiple compression standards have been initiated to address this. MPEG Video Coding for Machines (VCM)~\cite{VCM_standard} and MPEG Feature Coding for Machines (FCM)~\cite{FCM_standard} both aim to provide visual coding solutions for accurate machine-based analysis at low bit rates. The current version of JPEG AI~\cite{JPEGAI_standard} is still targeted at human viewing, but its future editions will address machine-based analysis.

%% --------------------------------------------------------------
\section{Conclusion}

We have presented the first systematic attempt to quantify the partition of global visual data between human viewers, AI systems, and both. Our main finding is that AI systems analyze approximately 92\% of all visual data by volume, with human-only viewing accounting for less than 1\%. This result is largely due to the enormous data volume produced by the autonomous and semi-autonomous vehicle sensor systems and the surveillance infrastructure. These sectors have grown rapidly over the past decade and continue to do so. 

Another finding is related to use cases for compressed visual data. Although the compression infrastructure in use today was developed primarily for human viewing, that use case now accounts for only 3\% of compressed visual data. According to our estimates, the dominant use case is human-machine consumption, followed by machine-based analysis without human viewing. 

The estimates derived in the paper are based on fairly sparse public data and involve various assumptions. These have been explicitly stated, and an attempt has been made to examine the sensitivity of conclusions to these assumptions. Despite this, the figures remain speculative. The hope is that a more thorough analysis will follow, based on more accurate data.

%% ---- References -------------------------------------------------------------
\bibliographystyle{ieeetr}
\bibliography{refs}

\end{document}